\documentclass[aps,pra,twocolumn,superscriptaddress]{revtex4-2}
\usepackage{amsmath,amssymb,amsfonts,bm}
\usepackage{graphicx}
\usepackage{booktabs}
\usepackage{hyperref}
\usepackage{physics}

\begin{document}

\title{Nonlinear Landau-Zener Crossings and Rabi Reversion in Warped Temporal Frames}

\author{Alexander Lopez}
 \email[To whom correspondence should be addressed. Electronic
 address: ]{alexlop@espol.edu.ec}
 \affiliation{Escuela Superior Polit\'ecnica del Litoral, ESPOL, Departamento de F\'isica, Facultad de Ciencias Naturales y Matem\'aticas, Campus Gustavo Galindo
 Km. 30.5 Via Perimetral, P. O. Box 09-01-5863, Guayaquil, Ecuador}
\author{Esther D. Guti\'errez}
\affiliation{Escuela Superior Polit\'ecnica del Litoral, ESPOL, Departamento de F\'isica, Facultad de Ciencias Naturales y Matem\'aticas, Campus Gustavo Galindo
 Km. 30.5 Via Perimetral, P. O. Box 09-01-5863, Guayaquil, Ecuador}

\begin{abstract}
Finite-time, nonlinear level crossings challenge standard Landau-Zener-St\"uckelberg-Majorana theory because abrupt turn-on near resonance and sweep deceleration induce nonlocal state mixing. By casting a constant-amplitude Rabi drive onto a unitary warped temporal frame, we unify asymmetric power-law sweeps under a single tunable temporal curvature. Crossing the linear sweep threshold triggers a bifurcation between frozen superlinear passages and decelerating sublinear sweeps; the latter stall near resonance and revert to a quasi-static Rabi manifold with persistent oscillations, a regime directly realizable using pure frequency-chirped pulses.
\end{abstract}

\maketitle
\section{Introduction}
The Landau-Zener-St\"uckelberg-Majorana (LZSM)~\cite{landau1932,zener1932,stuckelberg1932,majorana1932} model is a cornerstone of time-dependent quantum mechanics, governing nonadiabatic transitions across avoided crossings in platforms ranging from superconducting circuits~\cite{sillanpaa2006,shevchenko2010} and semiconductor quantum dots~\cite{petta2010} to ultracold atoms~\cite{zenesini2009}. While standard LZSM theory assumes an infinite, strictly linear sweep, modern quantum control relies on finite-time, nonlinear driving protocols~\cite{suominen1992,ashhab2022,lehto2012,vitanov1999,guery2019,bernardo2020,lima2025,zhang2026,ivakhnenko2023}. However, truncating a sweep at a finite initial time near resonance introduces boundary-layer state mixing and breaks time-reversal symmetry, causing standard asymptotic approximations to fail, particularly when the sweep velocity decelerates near the crossing~\cite{dykhne1962,davis1976,vitanov1996,vitanov1996-2,kenmoe2013,garanin2021}.

In this paper, we show that a unified family of asymmetric, finite-time power-law level crossings emerges naturally from a constant-amplitude Rabi drive~\cite{rabi1937,wang2015} cast onto a nonlinearly advancing temporal manifold via a conformable time reparametrization~\cite{khalil2014,anderson2019,cius2022}. In the resulting clock-time rotating frame, the effective Hamiltonian reads $H(\tau) = \delta_\alpha(\tau)\sigma_z + \xi\sigma_x$, governed by the power-law detuning
\begin{equation}\label{eq:intro_detuning} 
\delta_\alpha(\tau) = \frac{\Delta}{2}-\frac{\hbar\Omega}{2}\left(\frac{\alpha\tau}{t_0}\right)^{(1-\alpha)/\alpha},
\end{equation}
where $\alpha \in (0, 1]$ sets the temporal curvature and sweep exponent $p = (1-\alpha)/\alpha$. Unlike memory-kernel fractional models~\cite{tarasov2021,liu2023,hoang2025}, this local mapping preserves strictly unitary evolution while exposing three distinct dynamical regimes: superlinear ($\alpha < 0.5$), canonical linear ($\alpha = 0.5$), and sublinear ($\alpha > 0.5$) sweeps.

Crucially, we uncover that extreme deceleration in the sublinear regime stalls level separation near resonance, invalidating localized Landau-Zener approximations and forcing a reversion to a quasi-static driven Rabi manifold marked by persistent St\"uckelberg oscillations. To capture this nonlocal interference analytically, we introduce a non-perturbative regularized baseline paired with a hybrid dynamic-phase ansatz, benchmarked against an unconditionally unitary geometric integrator. Furthermore, because the coupling $\xi$ remains constant throughout the evolution, these warped-frame trajectories are directly realizable in the laboratory using pure frequency-chirped pulses without requiring simultaneous amplitude modulation. Our results provide a closed-form blueprint for tailoring nonadiabatic coherence and pulse shaping across warped temporal frames.

The remainder of this paper is organized as follows. In Sec.~\ref{sec:model}, we derive the clock-time rotating-frame Hamiltonian from the conformable time reparametrization, classify the three dynamical sweep regimes, and introduce our regularized baseline and hybrid dynamic-phase ansatz. In Sec.~\ref{sec:dynamics}, we benchmark real-time diabatic population dynamics across the superlinear, linear, and sublinear regimes using an unconditionally unitary geometric integrator. In Sec.~\ref{sec:coupling}, we analyze the coupling dependence and map the global $(\alpha, \xi)$ phase diagram, highlighting the bifurcation into persistent Rabi-like interference bands. Section~\ref{sec:experiment} translates these warped-frame trajectories into frequency-chirped, constant-envelope waveforms for superconducting transmons and AMO platforms, and Sec.~\ref{sec:conclusions} summarizes our conclusions and outlook. Technical derivations of the exact half-line Weber solution at $\alpha = 0.5$ and parameter details for the nonlinear asymptotic models ($\alpha \neq 0.5$) are provided in Appendices~\ref{app:LZ} and~\ref{app:B}, respectively.

\section{Conformable clock mapping and effective Hamiltonian}{\label{sec:model}}
To model evolution across a nonlinearly advancing temporal manifold, we parameterize time dilation via a power-law clock rate. Preserving dimensional consistency with quantum energy scales, we introduce the normalized Khalil conformable derivative of order $\alpha \in (0,1]$~\cite{khalil2014}, $\mathcal{D}_{t,\alpha} \equiv t_0^{\alpha-1}T_t^\alpha = (t/t_0)^{1-\alpha}\partial_t$, referenced to a characteristic timescale $t_0 > 0$. Defining the nonlinear clock coordinate~\cite{anderson2019}
\begin{equation}\label{conformable-clock}
\tau(t) = \frac{t_0}{\alpha}\left(\frac{t}{t_0}\right)^\alpha, \qquad \mathcal{D}_{t,\alpha} \equiv \frac{d}{d\tau},
\end{equation}
casts the conformable time-dependent Schr\"odinger equation $i\hbar\mathcal{D}_{t,\alpha}\ket{\Psi_\alpha (t)} = H(t)\ket{\Psi_\alpha(t)}$ into standard first-order evolution in the clock frame. Setting $\ket{\widetilde{\Psi}_\alpha(\tau)} \equiv \ket{\Psi_\alpha[t(\tau)]}$ yields
\begin{equation}\label{clock-schrodinger}
i\hbar\frac{d}{d\tau} \ket{\widetilde{\Psi}_\alpha(\tau)} = H[t(\tau)] \ket{\widetilde{\Psi}_\alpha(\tau)}.
\end{equation}
In the limit $\alpha\to 1$, the temporal metrics converge ($\tau\to t$) and Eq.~\eqref{clock-schrodinger} recovers the canonical Schr\"odinger equation. For a static Hermitian Hamiltonian $H_s$, Eq.~\eqref{clock-schrodinger} integrates directly to $\ket{\Psi_\alpha(t)} = U_\alpha(t)\ket{\Psi(0)}$, with the propagator
\begin{equation}\label{eq:static_propagator}
U_\alpha(t) = \exp\!\left[ -\frac{iH_st_0}{\alpha\hbar}\left(\frac{t}{t_0}\right)^\alpha \right].
\end{equation}
This operator remains strictly unitary ($U_\alpha^\dagger(t)U_\alpha(t)=\mathbf{1}$) on the forward temporal half-interval $t \ge 0$. Extending this definition to negative laboratory times ($t < 0$) forces the fractional power $(t/t_0)^\alpha$ to acquire a complex phase branch, generating a real exponential multiplier that breaks norm conservation. Restricting the timeline to $\tau \in [0, \infty)$ is therefore a physical requirement to preserve the closed $\text{SU}(2)$ topology of the state-vector evolution.

Consequently, on this forward half-interval, the conformable parameter does not intrinsically induce quantum state damping, distinguishing it from traditional fractional Schr\"odinger frameworks utilizing memory-dependent integro-differential kernels~\cite{laskin2017,naber2004,iomin2009}. In Caputo configurations, static generators force non-unitary state decay governed by Mittag-Leffler functions, making them naturally suited to describe open, dissipative non-Markovian environments~\cite{tarasov2021,wei2024,zu2025}. Conversely, the local nature of the conformable derivative completely avoids unphysical probability leakage, preserving the total state norm by modifying only the accumulated dynamic phase via the nonlinear clock $\tau(t)$. 

For explicitly time-dependent Hamiltonians, however, this nonlinear clock transformation breaks uniform time-translation invariance, reshaping the temporal profile of the driving field into asymmetric power-law sweeps that alter the fundamental bounds of nonadiabatic population transfer.
We apply this framework to the circularly polarized Rabi Hamiltonian in laboratory time~\cite{rabi1937,wang2015},
\begin{equation}\label{Rabi}
H_R(t) = \frac{\Delta}{2}\sigma_z + \xi\left( \sigma_x\cos\Omega t + \sigma_y\sin\Omega t \right),
\end{equation}
with bare splitting $\Delta>0$, transverse coupling $\xi$, and drive frequency $\Omega>0$. Inverting Eq.~\eqref{conformable-clock} gives
\begin{equation}\label{eq:t_of_tau}
t(\tau) = t_0\left(\frac{\alpha\tau}{t_0}\right)^{1/\alpha},   
\end{equation}
causing the laboratory phase $\Omega t(\tau)$ to chirp nonlinearly in clock time at the instantaneous rate $dt/d\tau = (\alpha\tau/t_0)^{(1-\alpha)/\alpha}$.

Applying the unitary rotating-frame transformation 
\begin{equation}\label{eq:rot_frame}
\ket{\widetilde{\Psi}_\alpha(\tau)} = R_\alpha(\tau)\ket{\Phi_\alpha(\tau)}, \qquad R_\alpha(\tau) = \exp\!\left[-\frac{i\Omega t(\tau)}{2}\sigma_z\right],
\end{equation}
eliminates the transverse oscillation and generates a geometric gauge term $-i\hbar R_\alpha^\dagger \partial_\tau R_\alpha$. The resulting clock-frame Hamiltonian takes the form
\begin{align}\label{eq:heff_deriv}
H_{\text{eff}}(\tau) &= R_\alpha^\dagger(\tau) H_R[t(\tau)] R_\alpha(\tau) - i\hbar R_\alpha^\dagger(\tau)\partial_\tau R_\alpha(\tau) \notag \\
&= \left[\frac{\Delta}{2} - \frac{\hbar\Omega}{2}\left(\frac{\alpha\tau}{t_0}\right)^{(1-\alpha)/\alpha}\right]\sigma_z + \xi\sigma_x,
\end{align}
which recovers the effective power-law Landau-Zener Hamiltonian of Eq.~\eqref{eq:intro_detuning} with $H(\tau) \equiv H_{\text{eff}}(\tau)$.

\begin{figure}[t]
\centering
\includegraphics[width=\linewidth]{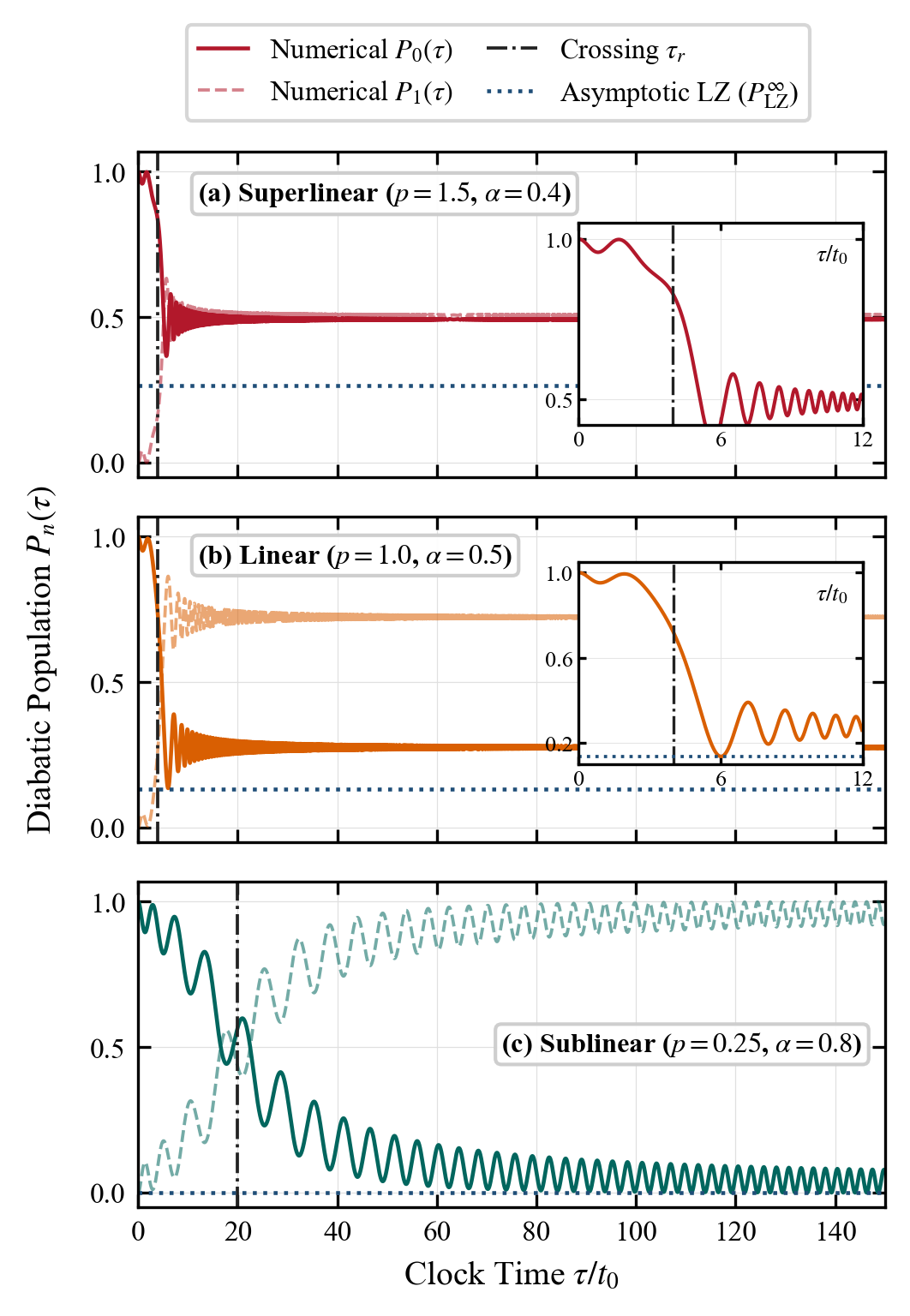}
\caption{\label{fig:time_evolution_final} 
Diabatic state populations $P_0(\tau)$ (solid) and $P_1(\tau)$ (dashed) across the three warped-clock regimes for $\Delta=4.0$, $\Omega=2.0$, and $\xi=0.4$ ($\hbar = t_0 = 1$). Vertical dash-dotted lines mark the resonance crossing $\tau_r$, and horizontal dotted lines denote the infinite-sweep Landau-Zener limit $P_{\mathrm{LZ}}^{\infty}$. (a) Superlinear ($\alpha=0.4$, $p=1.5$) and (b) linear ($p=1.0$, $\alpha=0.5$) sweeps rapidly separate the levels, freezing populations at steady plateaus offset from $P_{\mathrm{LZ}}^{\infty}$; insets resolve the early-time boundary transient ($\tau/t_0 \in [0, 12]$) across $\tau_r$. (c) Decelerating sublinear driving ($p=0.25$, $\alpha=0.8$) stalls level separation near $\tau_r$, sustaining nonlocal diabatic coupling and persistent St\"uckelberg oscillations.}
\end{figure}

Thus, a monochromatic drive in laboratory time maps rigorously onto an asymmetric power-law level sweep in clock time, governed by the exponent $p = (1-\alpha)/\alpha$ (Fig.~\ref{fig:time_evolution_final}):
\begin{equation}\label{eq:regimes}
\begin{cases}
0 < \alpha < 1/2 & (p > 1, \text{ superlinear sweep}), \\
\alpha = 1/2 & (p = 1, \text{ linear sweep}), \\
1/2 < \alpha < 1 & (0 < p < 1, \text{ sublinear sweep}).
\end{cases}
\end{equation}
While $\alpha = 1$ ($p=0$) yields a stationary detuning $\delta_1 = (\Delta-\hbar\Omega)/2$, any $0 < \alpha < 1$ produces a monotonic sweep crossing resonance ($\delta_\alpha(\tau_r) = 0$) at
\begin{equation}\label{conformable-resonance-clock}
\tau_{r} = \frac{t_0}{\alpha} \left( \frac{\Delta}{\hbar\Omega} \right)^{1/p},
\end{equation}
where $\xi$ opens an avoided crossing of minimum gap $2|\xi|$.

At the canonical linear boundary ($\alpha = 0.5$, $p = 1$), the dynamics reduces to a half-line LZSM sweep on $\tau \in [0, \infty)$ with characteristic scale $\tau_0 = t_0/\alpha = 2t_0$. Enforcing the initial diabatic state $\ket{\Phi_{0.5}(0)} = \ket{0}$ ($s = +1$) at the truncated boundary $\tau = 0$ yields the exact survival probability in terms of parabolic cylinder functions $D_\nu(z)$:
\begin{equation}\label{eq:weber_solution}
\begin{aligned}
P_{0}^{(\alpha=0.5)}(\tau_{\max}) = \Big| & C_{1,+1} D_{i\gamma}\!\left(e^{-i\pi/4}\tilde{\tau}_{\max}\right) \\
& + C_{2,+1} D_{-i\gamma-1}\!\left(e^{i\pi/4}\tilde{\tau}_{\max}\right) \Big|^2,
\end{aligned}
\end{equation}
where the dimensionless LZSM adiabaticity parameter $\gamma$ and scaled temporal coordinate $\tilde{\tau}_{\max}$ are defined as
\begin{equation}\label{eq:gamma_taumax}
\gamma = \frac{2\xi^2 t_0}{\hbar^2\Omega}, \qquad \tilde{\tau}_{\max} = \sqrt{\frac{\Omega}{2t_0}}(\tau_{\max} - \tau_r).
\end{equation}
The boundary coefficients $C_{1,+1}$ and $C_{2,+1}$ are determined by matching the initial state amplitude $\Phi_{0.5,+1}(0) = 1$ and its slope $\partial_\tau \Phi_{0.5,+1}(0) = -i\Delta/(2\hbar)$ at $\tau = 0$ via the invariant Wronskian of the parabolic cylinder basis (see Appendix~\ref{app:LZ} for the explicit matrix representation and full derivation).

For $\alpha \neq 0.5$, the nonlinear sweep dynamics divides into two distinct asymptotic regimes. In the accelerated superlinear regime ($\alpha < 0.5$, $p > 1$), rapid temporal acceleration past $\tau_r$ compresses nonadiabatic transitions into a narrow interaction window. Linearizing the sweep velocity around $\tau_r$ yields
\begin{equation}\label{eq:sweep_velocity}
v_\alpha \equiv |\partial_\tau \delta_\alpha(\tau_r)| = \frac{\hbar\Omega p}{2t_0}\left(\frac{\Delta}{\hbar\Omega}\right)^{(p-1)/p}.
\end{equation}
Stabilizing the finite-time boundary layer at $\tau = 0$ via a non-perturbative $(\delta_0^2 + \xi^2)^{-3}$ denominator regularization (with initial detuning $\delta_0 = \Delta/2$) captures the asymptotic survival probability $P_{\mathrm{LZ}}(\xi)$ across all coupling strengths:
\begin{equation}\label{eq:plz_regularized}
P_{\mathrm{LZ}}(\xi) = P_{\mathrm{LZ}}^{\infty}(\xi) - \tilde{\kappa}_0 \frac{\xi^2 (\hbar v_\alpha)^2}{(\delta_0^2 + \xi^2)^3} \left[1 - P_{\mathrm{LZ}}^{\infty}(\xi)\right],
\end{equation}
where $P_{\mathrm{LZ}}^{\infty}(\xi) = \exp[-2\pi\xi^2/(\hbar v_\alpha)]$ is the localized Landau-Zener survival factor evaluated at the linearized crossing velocity $v_\alpha$ of Eq.~\eqref{eq:sweep_velocity}, $\delta_0 = \Delta/2$, and $\tilde{\kappa}_0$ is a dimensionless boundary-regularization coefficient ($\tilde{\kappa}_0 = 0$ at $\alpha = 0.5$ under adiabatic initialization, and $\tilde{\kappa}_0 = 3/32$ for $\alpha \neq 0.5$; see Appendix~\ref{app:B} for parameter details).

Conversely, localized crossing approximations fail in the decelerating sublinear regime ($\alpha > 0.5$, $0 < p < 1$), where temporal stagnation traps the system near resonance in a prolonged diabatic mixing zone. To capture the resulting nonlocal St\"uckelberg interference, we introduce a hybrid baseline-phase ansatz that superimposes global adiabatic phase accumulation onto the regularized Landau-Zener baseline:
\begin{equation}\label{eq:hybrid_model1}
P_{0}^{(\alpha > 0.5)}(\tau_{\max}) \approx P_{\mathrm{LZ}}(\xi) + A(\xi) \cos\!\left[ \Phi_{\mathrm{dyn}}(\tau_{\max}) \right],
\end{equation}
where $P_{\mathrm{LZ}}(\xi)$ is the regularized survival baseline of Eq.~\eqref{eq:plz_regularized},
\begin{equation}\label{eq:hybrid_amp}
A(\xi) = a_0 \left(\frac{\xi}{\xi_0 + \xi}\right) \left[1 - P_{\mathrm{LZ}}(\xi)\right]
\end{equation}
quantifies the boundary-layer state hybridization amplitude (vanishing in both the $\xi \to 0$ diabatic and $P_{\mathrm{LZ}} \to 1$ limits), and
\begin{equation}\label{eq:phi_dyn}
\Phi_{\mathrm{dyn}}(\tau_{\max}) = \frac{2}{\hbar} \int_{0}^{\tau_{\max}} \sqrt{\delta_{\alpha}^{2}(\tau) + \xi^{2}}\, d\tau
\end{equation}
is the accumulated adiabatic dynamical phase. Crucially, as $\alpha \to 1$, the effective crossing slope $v_\alpha$ vanishes while the instantaneous gap $\sqrt{\delta_\alpha^2(\tau) + \xi^2}$ approaches the constant Rabi splitting $\sqrt{\delta_1^2 + \xi^2}$, smoothly converting Eq.~\eqref{eq:hybrid_model1} into persistent, undamped Rabi oscillations.

\section{Real-time dynamics and geometric shielding}\label{sec:dynamics}

To benchmark our analytical framework across the $(\alpha, \xi)$ parameter space, we integrate the clock-time Schr\"odinger equation via an unconditionally unitary Crank-Nicolson geometric scheme (in dimensionless units $\hbar = t_0 = 1$, with $\Delta = 4.0$ and $\Omega = 2.0$), which preserves state normalization to machine precision over extended evolution times. 
Figure~\ref{fig:time_evolution_final} illustrates the resulting diabatic population dynamics $P_0(\tau) = |\langle 0|\Phi_\alpha(\tau)\rangle|^2$ across the three dynamical regimes at fixed coupling $\xi = 0.4$.

In the accelerated superlinear regime ($\alpha = 0.4$, $p = 1.5$; Fig.~\ref{fig:time_evolution_final}(a)), rapid temporal acceleration ($\delta_\alpha \sim -\tau^{1.5}$) confines nonadiabatic mixing to a narrow window around $\tau_r$. Brief St\"uckelberg oscillations emerge immediately past resonance, but aggressive level separation rapidly decouples the diabatic states, freezing the survival probability onto an asymptotic plateau ($P_0 \approx 0.74$). This geometric shielding is faithfully reproduced by our regularized superlinear model.

A similar asymptotic freezing occurs at the linear boundary ($\alpha = 0.5$, $p = 1.0$; Fig.~\ref{fig:time_evolution_final}(b)). However, the numerical survival plateau ($P_0 \approx 0.27$) sits distinctly below the idealized infinite-time Landau-Zener prediction ($P_{\mathrm{LZ}}^{\infty} \approx 0.37$). This offset directly reflects the finite-time turn-on at $\tau = 0$: initiating the sweep near resonance ($\delta_0 = \Delta/2 = 2.0$) induces an immediate boundary-layer projection mismatch that mixes the diabatic states prior to crossing, permanently lowering the asymptotic ceiling as captured by the exact finite-time Weber solution of Eq.~\eqref{eq:weber_solution}.

Conversely, the decelerating sublinear regime ($\alpha = 0.8$, $p = 0.25$; Fig.~\ref{fig:time_evolution_final}(c)) completely dissolves the localized crossing picture. Because $\delta_\alpha \sim -\tau^{0.25}$ expands too slowly past $\tau_r$ to decouple the modes, the system remains trapped in a prolonged mixing window, reverting to a globally coherent quasi-static Rabi manifold. Rather than freezing, populations undergo persistent St\"uckelberg oscillations governed by the instantaneous adiabatic splitting
\begin{equation}\label{eq:inst_freq}
\omega(\tau) = \frac{2}{\hbar}\sqrt{\delta_\alpha^2(\tau) + \xi^2} = \frac{d\Phi_{\mathrm{dyn}}}{d\tau},
\end{equation}
while the prolonged resonance dwell time drives near-complete adiabatic inversion ($P_0 \to 0$).

\begin{figure}[t]
\centering
\includegraphics[width=\linewidth]{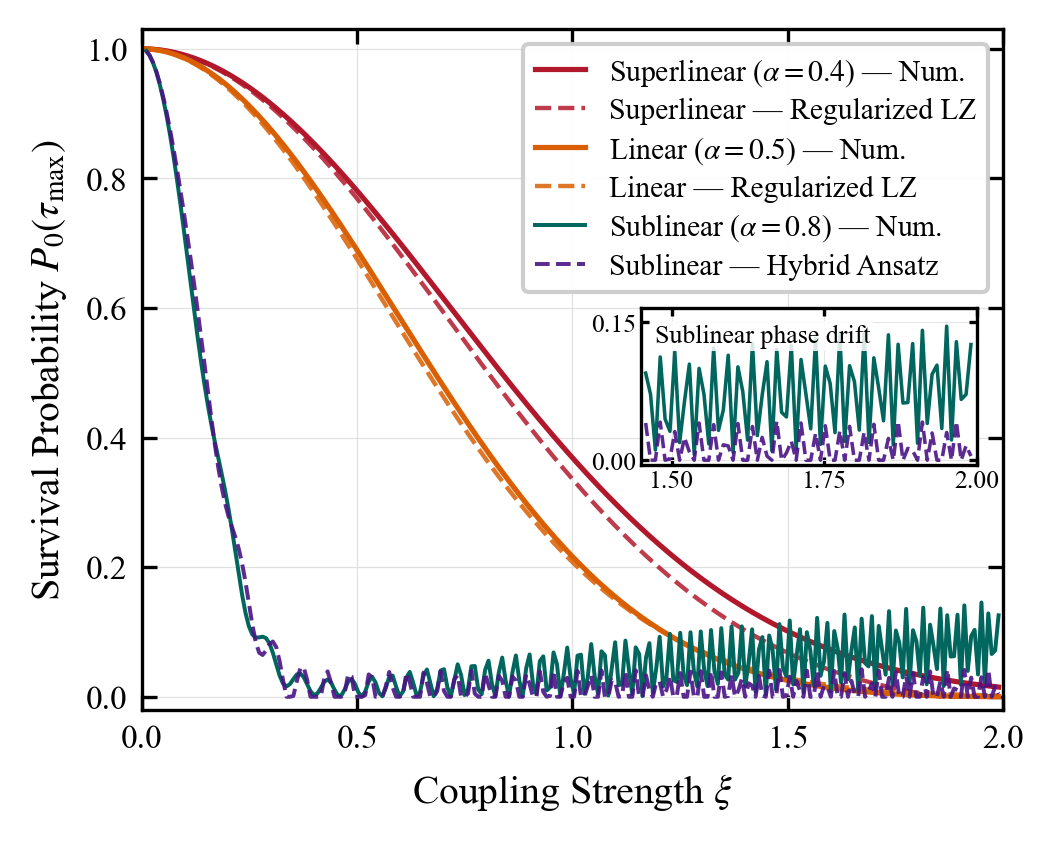}
\caption{\label{fig:xi_sweep} 
Asymptotic survival probability $P_0(\tau_{\max})$ at $\tau_{\max}=250$ versus coupling strength $\xi$ across the three warped-clock regimes ($\Delta=4.0$, $\Omega=2.0$, $\hbar = 1$, and $t_0 = \hbar/\Delta$), initialized in the instantaneous adiabatic eigenstate at $\tau = 0$. Solid lines show exact unitary numerical results; dashed lines show the regularized Landau-Zener baseline [Eq.~\eqref{eq:plz_regularized}] for the superlinear ($\alpha=0.4$, $p=1.5$) and linear ($\alpha=0.5$, $p=1.0$) sweeps, and the hybrid baseline-phase ansatz [Eq.~\eqref{eq:hybrid_model1}] for the sublinear sweep ($\alpha=0.8$, $p=0.25$). The inset resolves the strong-coupling phase drift ($\xi \in [1.45, 2.0]$) in the sublinear regime.}
\end{figure}

\section{Coupling dependence and boundary breakdown}\label{sec:coupling}

We next evaluate the asymptotic survival probability $P_0(\tau_{\max})$ at $\tau_{\max}=250$ across $\xi \in [0, 2.0]$ in Fig.~\ref{fig:xi_sweep}. To isolate pure nonadiabatic Landau-Zener transitions from bare-basis projection mismatch, we initialize the system in the instantaneous upper adiabatic eigenstate at $\tau = 0$, $\ket{\psi_+(0)} = \cos(\theta_0/2)\ket{0} + \sin(\theta_0/2)\ket{1}$ with mixing angle $\tan\theta_0 = \xi/\delta_0$. At the canonical linear boundary ($\alpha = 0.5$, $p = 1.0$), our $(\delta_0^2 + \xi^2)^{-3}$-regularized baseline tracks the exact numerical curve across the full coupling spectrum without polynomial divergence. In the superlinear regime ($\alpha = 0.4$, $p = 1.5$), the regularized baseline remains accurate for weak driving ($\xi \le 0.6$), while stronger coupling ($\xi > 0.6$) leaves a small residual elevation in the numerical survival probability where rapid temporal acceleration amplifies higher-order boundary-layer corrections. 

For the decelerating sublinear sweep ($\alpha = 0.8$, $p = 0.25$), the hybrid baseline-phase ansatz of Eq.~\eqref{eq:hybrid_model1} captures both the sharp initial population drop ($\xi \lesssim 0.3$) and the St\"uckelberg oscillation frequency across weak-to-intermediate couplings ($\xi \le 0.7$). Beyond $\xi > 0.7$ (inset), severe temporal deceleration combined with strong driving locks the system into a persistent quasi-static Rabi mixing regime, producing growing oscillation amplitudes and a systematic phase drift relative to the first-order adiabatic action integral.

\begin{figure}[t]
\centering
\includegraphics[width=\linewidth]{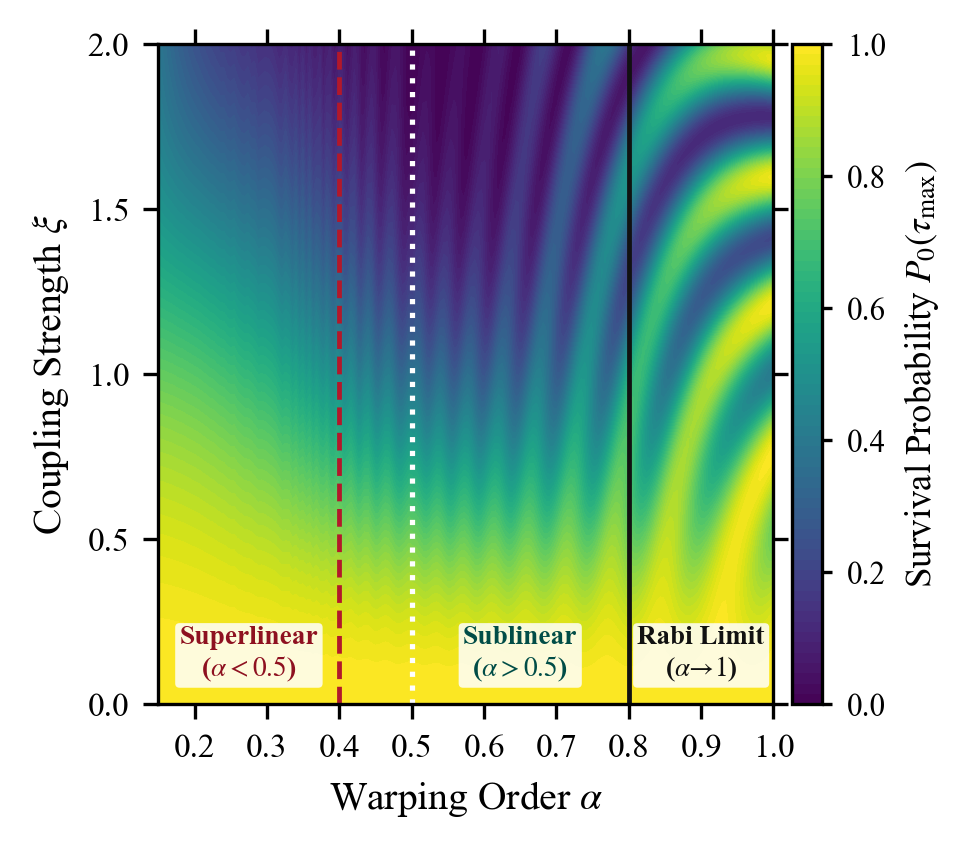}
\caption{\label{fig:phase_space_map} 
Parameter-space map of the survival probability $P_0(\tau_{\mathrm{max}})$ across the continuous $(\alpha, \xi)$ grid ($\Delta = 4.0$, $\Omega = 6.0$, $\hbar = \tau_0 = 1$), evaluated across an adaptive crossing window centered on $\tau_r$. Vertical lines mark the three benchmark cuts ($\alpha = 0.4$, crimson dashed; $\alpha = 0.5$, white dotted; $\alpha = 0.8$, black solid). For $\alpha < 0.5$, the smooth monotonic gradient reflects rapid decoupling during an accelerated passage. Crossing $\alpha = 0.5$ triggers a structural bifurcation into curved St\"uckelberg interference fringes driven by prolonged mixing near resonance, which amplify into full-visibility Rabi interference bands as $\alpha \to 1$ upon reversion to a stationary, continuously driven Rabi manifold.}
\end{figure}

Figure~\ref{fig:phase_space_map} maps the global survival landscape across the continuous $(\alpha, \xi)$ parameter space at $\Delta = 4.0$ and $\Omega = 6.0$ ($\hbar = \tau_0 = 1$, with $\tau_0 \equiv t_0/\alpha$), where choosing $\hbar\Omega > \Delta$ keeps the resonance crossing $\tau_r$ bounded across the entire $\alpha \in (0, 1]$ interval. To resolve stiff superlinear sweeps ($\alpha \to 0$) alongside extended sublinear crossings without boundary truncation artifacts, we propagate the initial adiabatic state across an adaptive symmetric clock-time window centered on $\tau_r$. Whenever the lower window boundary extends to $\tau < 0$, we apply the odd-parity continuation $\mathrm{sgn}(\tau)|\tau/\tau_0|^p$ directly to the effective clock-time detuning $\delta_\alpha(\tau)$ to isolate bulk crossing behavior while preserving strict unitarity. All simulations are benchmarked against our unconditionally unitary Crank-Nicolson Cayley integrator~\cite{crank1947,lalovic2022}, confirming $\text{SU}(2)$ norm preservation to within $\le 10^{-15}$.

 The phase diagram in Fig.~\ref{fig:phase_space_map} reveals a sharp structural bifurcation across the linear boundary $\alpha = 0.5$: the superlinear domain ($\alpha < 0.5$) displays a smooth, monotonic gradient reflecting single-passage adiabatic freezing, whereas the sublinear domain ($\alpha > 0.5$) erupts into curved St\"uckelberg interference fringes governed by iso-action contours of the accumulated dynamic phase $\Phi_{\mathrm{dyn}}(\alpha, \xi)$. As $\alpha \to 1$, sweep deceleration stalls the crossing entirely, amplifying these fringes into full-visibility Rabi interference bands that signal the physical reversion to a stationary, continuously driven Rabi manifold.

\section{Experimental realization via chirped pulse shaping}\label{sec:experiment}

In physical platforms operating in ordinary laboratory time $\tau$, the effective clock-frame Hamiltonian $H(\tau) = \delta_\alpha(\tau)\sigma_z + \xi\sigma_x$ can be synthesized directly without amplitude modulation. Consider a two-level system with bare transition frequency $\omega_0$ driven by a constant-amplitude transverse field of Rabi frequency $\Omega_R = 2\xi/\hbar$ and programmable carrier phase $\Phi(\tau)$:
\begin{equation}\label{eq:lab_drive}
H_{\mathrm{lab}}(\tau) = \frac{\hbar\omega_0}{2}\sigma_z + \hbar\Omega_R\cos[\Phi(\tau)]\sigma_x.
\end{equation}
Under the rotating-wave approximation ($\Omega_R \ll \omega_0$), transforming into the instantaneous drive frame via $U(\tau) = \exp[-i\Phi(\tau)\sigma_z/2]$ yields the effective detuning $\delta_\alpha(\tau) = \hbar[\omega_0 - \dot{\Phi}(\tau)]/2$. Matching Eq.~\eqref{eq:intro_detuning} prescribes a pure power-law carrier frequency chirp,
\begin{equation}\label{eq:awg_chirp}
\omega_{\mathrm{AWG}}(\tau) \equiv \dot{\Phi}(\tau) = \omega_{\mathrm{offset}} + \Omega\left(\frac{\alpha\tau}{t_0}\right)^{(1-\alpha)/\alpha},
\end{equation}
with static offset $\omega_{\mathrm{offset}} = \omega_0 - \Delta/\hbar$. Integrating Eq.~\eqref{eq:awg_chirp} gives the exact baseband phase profile loaded into an arbitrary waveform generator (AWG),
\begin{equation}\label{eq:awg_phase}
\Phi(\tau) = \Phi_0 + \omega_{\mathrm{offset}}\tau + \Omega t_0\left(\frac{\alpha\tau}{t_0}\right)^{1/\alpha},
\end{equation}
which maps the warped-frame time dilation $t(\tau)$ directly onto the programmed carrier phase.

For a superconducting transmon qubit ($\omega_0/2\pi \approx 5~\mathrm{GHz}$) with reference timescale $t_0 = 10~\mathrm{ns}$, our dimensionless benchmark parameters ($\Delta = 4.0$, $\Omega = 2.0$, and $\xi \in [0, 2.0]$) correspond to $\Delta/h \approx 63.7~\mathrm{MHz}$, $\Omega/2\pi \approx 31.8~\mathrm{MHz}$, and $\Omega_R/2\pi \lesssim 63.7~\mathrm{MHz}$. These drive scales remain well below typical transmon anharmonicities ($|\eta|/2\pi \sim 200\text{--}300~\mathrm{MHz}$), preserving the effective two-level subspace while completing the sweep within $\tau_{\max} \sim 0.1\text{--}2.5~\mu\mathrm{s}$—an order of magnitude shorter than standard superconducting coherence times ($T_1, T_2 \gtrsim 50~\mu\mathrm{s}$). In the superlinear regime ($\alpha < 0.5$), truncating $\tau_{\max}$ once the diabatic plateau stabilizes keeps the total frequency excursion $\Delta\omega_{\max} = \Omega(\alpha\tau_{\max}/t_0)^{(1-\alpha)/\alpha}$ comfortably inside standard GHz-class AWG bandwidths.

Because the pulse envelope $\Omega_R$ remains strictly constant throughout the sweep, this protocol avoids the nonlinear IQ-mixer compression, amplifier saturation, and transient pulse-ringing distortions that often degrade amplitude-shaped Landau-Zener controls. Beyond circuit QED architectures~\cite{sillanpaa2006,shevchenko2010}, the same constant-envelope phase modulation can be implemented directly via acousto-optic or electro-optic modulators in trapped-ion qubits and ultracold atomic ensembles~\cite{zenesini2009}, providing an immediate experimental testbed for observing the bifurcation between superlinear geometric shielding and sublinear Rabi reversion.

\section{Conclusions and outlook}\label{sec:conclusions}

In summary, we have demonstrated that casting the canonical Rabi problem onto a nonlinearly advancing temporal frame maps a constant-amplitude drive onto an asymmetric power-law Landau-Zener sweep while strictly preserving unitary $\text{SU}(2)$ evolution. Across the $(\alpha, \xi)$ phase diagram, tuning the temporal curvature $\alpha$ drives a structural bifurcation from frozen superlinear passages ($\alpha < 0.5$) to decelerating sublinear sweeps ($\alpha > 0.5$), where sweep stagnation and finite-time boundary-layer mixing at $\tau = 0$ dissolve the localized crossing picture in favor of a quasi-static Rabi manifold with persistent St\"uckelberg oscillations. Together with the exact half-line Weber solution at $\alpha = 0.5$, our non-perturbative regularized baseline and hybrid dynamic-phase ansatz provide a closed-form analytical framework capturing these nonlocal interference regimes across weak-to-intermediate couplings.

Looking forward, translating warped temporal sweeps into pure frequency-chirped, constant-envelope waveforms offers a hardware-friendly blueprint for pulse engineering, shortcuts to adiabaticity~\cite{bernardo2020}, and coherence control in circuit QED, trapped-ion, and ultracold-atom platforms. Beyond closed two-level systems, this conformable clock framework naturally invites extensions to dissipative open quantum systems~\cite{wei2024,zu2025,kee2024,lopez2025,filippis2023}, multilevel Rydberg or superconducting networks, and optimal control protocols tailored to non-Markovian or time-dependent environments.

\appendix
\section{Exact solution of the linear conformable-clock regime ($\alpha = 0.5$)}
\label{app:LZ}

For the canonical linear sweep regime ($\alpha=0.5$, corresponding to $p=1$), we rescale the conformable clock coordinate via the characteristic clock timescale $\tau_0 = t_0/\alpha = 2t_0$ to define the real-valued dimensionless parameters
\begin{equation}\label{dimensionless-LZ-variables}
\tau'=\frac{\tau}{\tau_0}, \qquad \Delta'=\frac{\Delta\tau_0}{\hbar}, \qquad \Omega'=\Omega\tau_0, \qquad \xi'=\frac{\xi\tau_0}{\hbar},
\end{equation}
which hold for any reference timescale $t_0 > 0$ (such as $\hbar = t_0 = 1$ used in our numerical simulations, or $t_0 = \hbar/\Delta$ where $\Delta' = 2$). Under this rescaling, the rotating-frame conformable Schr\"odinger equation simplifies to the dimensionless spinor equation
\begin{equation}\label{canonical-LZ-equation}
i\frac{d}{d\tau'}\ket{\Phi_{0.5}(\tau')} = \left[ \frac{\Delta'-\Omega'\tau'}{2}\sigma_z + \xi'\sigma_x \right] \ket{\Phi_{0.5}(\tau')}.
\end{equation}
Differentiating Eq.~\eqref{canonical-LZ-equation} with respect to $\tau'$ decouples the coupled first-order system into a second-order matrix differential equation governing the state vector:
\begin{equation}\label{LZ-second-order-vector}
-\frac{d^2}{d\tau'^2} \ket{\Phi_{0.5}} = \left[ \frac{(\Delta'-\Omega'\tau')^2}{4} + \xi'^2 - \frac{i\Omega'}{2}\sigma_z \right] \ket{\Phi_{0.5}}.
\end{equation}
Isolating the individual scalar spinor components $\Phi_{0.5,s}(\tau')$ yields the uncoupled wave equations
\begin{equation}\label{eq:main2}
\frac{d^2\Phi_{0.5,s}(\tau')}{d\tau'^2} + \left[\frac{(\Omega'\tau' - \Delta')^2}{4}+\xi'^2-\frac{is\Omega'}{2}\right]\Phi_{0.5,s}(\tau') = 0,
\end{equation}
where $s=\pm1$ indexes the diabatic channels. To shift the quadratic potential minimum to the origin, we introduce the centered, real-valued coordinate
\begin{equation}\label{eq:x_transform}
x = \sqrt{\Omega'} \left( \tau' - \frac{\Delta'}{\Omega'} \right), \qquad \frac{d^2}{d\tau'^2} = \Omega' \frac{d^2}{dx^2},
\end{equation}
which coincides with the scaled coordinate $\tilde{\tau}$ defined in Eq.~\eqref{eq:gamma_taumax}. Substituting Eq.~\eqref{eq:x_transform} into Eq.~\eqref{eq:main2} and dividing through by $\Omega'$ reduces the equation to
\begin{equation}\label{eq:scaled_app}
\frac{d^2\Phi_{0.5,s}}{dx^2} + \left[ \frac{x^2}{4} + \frac{\xi'^2}{\Omega'} - \frac{is}{2} \right] \Phi_{0.5,s} = 0.
\end{equation}

Since the standard Weber differential equation requires a negative quadratic potential term ($-z^2/4$) to define parabolic cylinder functions~\cite{whittaker1927,olver2010}, we rotate the real-axis coordinate into the complex plane via $z = e^{-i\pi/4} x$, which transforms the second derivative as $\frac{d^2}{dx^2} = -i \frac{d^2}{dz^2}$. Multiplying Eq.~\eqref{eq:scaled_app} by $i$ recovers the canonical parabolic cylinder form
\begin{equation}\label{eq:weber_standard_app}
\frac{d^2\Phi_{0.5,s}}{dz^2} + \left[ \nu_s + \frac{1}{2} - \frac{z^2}{4} \right] \Phi_{0.5,s} = 0,
\end{equation}
with the complex order parameter
\begin{equation}\label{eq:nu_s}
\nu_s = i\gamma + \frac{s-1}{2},
\end{equation}
where $\gamma = \xi'^2/\Omega' = \xi^2\tau_0/(\hbar^2\Omega) = 2\xi^2 t_0/(\hbar^2\Omega)$ is the dimensionless Landau-Zener adiabaticity parameter.

Because conformable temporal evolution is restricted to the forward half-interval $\tau' \in [0, \infty)$, the initial time $\tau'=0$ maps to a finite negative initial coordinate $x_0 = -\Delta'/\sqrt{\Omega'} = -\sqrt{\Omega/(2t_0)}\tau_r$, while the avoided crossing sits at $x=0$. The general solution to Eq.~\eqref{eq:weber_standard_app} is a linear combination of linearly independent parabolic cylinder functions:
\begin{equation}\label{eq:appendix_general_combination}
\Phi_{0.5,s}(x) = C_{1,s} D_{\nu_s}\!\left(e^{-i\pi/4}x\right) + C_{2,s} D_{-\nu_s-1}\!\left(e^{i\pi/4}x\right).
\end{equation}
Matching the wavefunction and its derivative at the finite initial boundary $x=x_0$ ($\tau'=0$) maps the integration constants $C_{1,s}$ and $C_{2,s}$ onto the initial state via
\begin{equation}\label{eq:boundary_matrix}
\begin{pmatrix} C_{1,s} \\ C_{2,s} \end{pmatrix} = \frac{1}{W_s} \begin{pmatrix} d'_{2,s} & -d_{2,s} \\ -d'_{1,s} & d_{1,s} \end{pmatrix} \begin{pmatrix} \Phi_{0.5,s}(0) \\ \frac{1}{\sqrt{\Omega'}}\Phi'_{0.5,s}(0) \end{pmatrix},
\end{equation}
where $\Phi'_{0.5,s}(0) \equiv \left.\frac{d\Phi_{0.5,s}}{d\tau'}\right|_{\tau'=0}$ and the boundary basis values are explicitly defined as
\begin{align}\label{eq:boundary_values}
d_{1,s} &= D_{\nu_s}\!\left(e^{-i\pi/4}x_0\right), \quad & d_{2,s} &= D_{-\nu_s-1}\!\left(e^{i\pi/4}x_0\right), \nonumber\\
d'_{1,s} &= e^{-i\pi/4} D'_{\nu_s}\!\left(e^{-i\pi/4}x_0\right), \quad & d'_{2,s} &= e^{i\pi/4} D'_{-\nu_s-1}\!\left(e^{i\pi/4}x_0\right),
\end{align}
with primes on $D'_\nu(z)$ denoting differentiation with respect to the complex argument $z$. The corresponding invariant complex Wronskian is given by
\begin{equation}\label{eq:wronskian}
W_s = d_{1,s}d'_{2,s}-d_{2,s}d'_{1,s} = -i e^{-i\pi/4}e^{-i\pi\nu_s/2},
\end{equation}
where the additional factor $e^{-i\pi/4}$ arises from the chain rule under $z=e^{-i\pi/4}x$ because the derivatives entering $W_s$ are taken with respect to $x$.

In the asymptotic future ($\tau' \to \infty$, or $x \to +\infty$), the first parabolic cylinder function argument is $z = e^{-i\pi/4}x$ ($\arg z = -\pi/4$), whereas the second is $iz = e^{i\pi/4}x$ ($\arg(iz) = \pi/4$). Both arguments lie strictly within the principal asymptotic sector $|\arg w| < 3\pi/4$~\cite{olver2010}. Applying the large-argument expansion
\begin{equation*}
D_{\mu}(w) \sim w^{\mu}e^{-w^2/4},
\end{equation*}
the two basis functions entering Eq.~\eqref{eq:appendix_general_combination} behave as
\begin{align*}
D_{\nu_s}\!\left(e^{-i\pi/4}x\right)
&\sim \left(e^{-i\pi/4}x\right)^{\nu_s} \exp\!\left[-\frac{\left(e^{-i\pi/4}x\right)^2}{4}\right] \\
&= e^{-i\pi\nu_s/4} x^{\nu_s}e^{ix^2/4},
\end{align*}
and
\begin{align*}
D_{-\nu_s-1}\!\left(e^{i\pi/4}x\right)
&\sim \left(e^{i\pi/4}x\right)^{-\nu_s-1} \exp\!\left[-\frac{\left(e^{i\pi/4}x\right)^2}{4}\right] \\
&= e^{-i\pi(\nu_s+1)/4} x^{-\nu_s-1}e^{-ix^2/4}.
\end{align*}
The phase factors $e^{-i\pi\nu_s/4}$ and $e^{-i\pi(\nu_s+1)/4}$ originate from the complex powers of the rotated arguments and cannot be omitted because $\nu_s$ is complex. Substituting both expansions into Eq.~\eqref{eq:appendix_general_combination} gives
\begin{equation}\label{eq:appendix_weber_asymptotic}
\begin{aligned}
\Phi_{0.5,s}(x \to \infty) \sim\;& C_{1,s}e^{-i\pi\nu_s/4} x^{\nu_s}e^{ix^2/4} \\
&+ C_{2,s}e^{-i\pi(\nu_s+1)/4} x^{-\nu_s-1}e^{-ix^2/4}.
\end{aligned}
\end{equation}

Writing $\nu_s = a_s + i\gamma$ with real part $a_s = (s-1)/2$, the complex powers separate into amplitude and logarithmic phase factors,
\begin{equation*}
x^{\nu_s} = x^{a_s}e^{i\gamma\ln x}, \qquad x^{-\nu_s-1} = x^{-a_s-1}e^{-i\gamma\ln x},
\end{equation*}
while
\begin{equation*}
e^{-i\pi\nu_s/4} = e^{\pi\gamma/4}e^{-i\pi a_s/4}, \quad e^{-i\pi(\nu_s+1)/4} = e^{\pi\gamma/4}e^{-i\pi(a_s+1)/4}.
\end{equation*}
Therefore, the asymptotic spinor component takes the form
\begin{align*}
\Phi_{0.5,s}(x\to\infty)
\sim e^{\pi\gamma/4}\Bigg[
&C_{1,s}x^{a_s} e^{i\left(x^2/4 + \gamma\ln x - \pi a_s/4\right)} \\
+& C_{2,s}x^{-a_s-1} e^{-i\left(x^2/4 + \gamma\ln x + \pi(a_s+1)/4\right)}
\Bigg],
\end{align*}
demonstrating explicitly that the complex coordinate rotation produces a common amplification factor $e^{\pi\gamma/4}$ in both branches. Using $|A+B|^2 = |A|^2 + |B|^2 + 2\,\mathrm{Re}(AB^*)$, the diagonal intensities are $|A|^2 = |C_{1,s}|^2 x^{2a_s}$ and $|B|^2 = |C_{2,s}|^2 x^{-2a_s-2}$, while $a_s$ cancels identically from the relative phase of the cross term:
\begin{equation*}
AB^* = C_{1,s}C_{2,s}^* x^{-1} \exp\!\left[i\left(\frac{x^2}{2} + 2\gamma\ln x + \frac{\pi}{4}\right)\right].
\end{equation*}
Combining these contributions yields the asymptotic channel probability
\begin{equation}\label{eq:appendix_weber_probability_final}
\begin{aligned}
|\Phi_{0.5,s}(x \to \infty)|^2
\approx &e^{\pi\gamma/2}\Bigg[
|C_{1,s}|^2x^{2a_s} + |C_{2,s}|^2x^{-2a_s-2} \\
&+ 2\,\mathrm{Re}\!\left(C_{1,s}C_{2,s}^*x^{-1} e^{i\left(\frac{x^2}{2} + 2\gamma\ln x + \frac{\pi}{4}\right)}\right)
\Bigg].
\end{aligned}
\end{equation}
Initializing the system in the diabatic channel $s = +1$ ($a_{+1} = 0$, with $\Phi_{0.5,+1}(0)=1$ and $\Phi_{0.5,-1}(0)=0$), Eq.~\eqref{eq:appendix_weber_probability_final} reduces to the survival probability $P_0^{(\alpha=0.5)}(x \to \infty) = e^{\pi\gamma/2}|C_{1,+1}|^2 + \mathcal{O}(x^{-1})$. The finite initial boundary $x_0 = -\Delta'/\sqrt{\Omega'}$ enters through $C_{1,+1}$ and $C_{2,+1}$: it shifts the frozen asymptotic plateau away from the infinite-sweep Landau-Zener limit $P_{\mathrm{LZ}}^{\infty} = e^{-2\pi\gamma}$ (recovered as $x_0 \to -\infty$, where $|C_{1,+1}| \to e^{-5\pi\gamma/4}$) and drives the $\mathcal{O}(x^{-1})$ chirped boundary-layer oscillations seen in Fig.~\ref{fig:time_evolution_final}(b) of the main text.

\section{Nonlinear conformable-clock regimes ($\alpha \neq 0.5$)}
\label{app:B}

When $\alpha \neq 0.5$ ($p \neq 1$), the physical diabatic crossing point remains localized within the forward positive temporal domain at the resonance clock time
\begin{equation}\label{eq:tau_r_app}
\tau_r = \frac{t_0}{\alpha}
\left(
\frac{\Delta}{\hbar\Omega}
\right)^{1/p},
\end{equation}
which follows directly from the crossing condition $\delta_\alpha(\tau_r) = 0$. The mathematical strategy and emergent transition probabilities depend fundamentally on how the instantaneous sweep velocity accelerates or decelerates through this localized resonance zone, as summarized in Table~\ref{tab:regimes_app}.

\begin{table*}[t]
\caption{\label{tab:regimes_app}Classification of Landau-Zener dynamics on the conformable half-interval $\tau \in [0, \infty)$.}
\begin{ruledtabular}
\begin{tabular}{llll}
Regime & Power Index & Sweep Velocity at $\tau_r$ & Boundary ($\tau=0$) \\
\hline
1) $\alpha < 0.5$ & $p > 1$ (Superlinear) & High / Accelerating $|\dot{\delta}_\alpha(\tau_r)|$ & Smooth turn-on / Weak mixing \\
2) $\alpha = 0.5$ & $p = 1$ (Linear) & Constant velocity sweep & Moderate mixing (Weber exact) \\
3) $\alpha > 0.5$ & $0 < p < 1$ (Sublinear) & Low / Decelerating $|\dot{\delta}_\alpha(\tau_r)|$ & Singular slope / Strong mixing \\
\end{tabular}
\end{ruledtabular}
\end{table*}
Since exact analytical solutions in terms of standard parabolic cylinder functions are unavailable when $p \neq 1$, we deploy two complementary effective formulations to map the nonlinear crossing mechanics back to physical transition probabilities.

\subsection{Non-perturbative regularized baseline for superlinear sweeps ($\alpha < 0.5$)}
\label{app:superlinear_baseline}

In the accelerated superlinear regime ($\alpha < 0.5$, $p > 1$), rapid temporal acceleration past $\tau_r$ compresses nonadiabatic transitions into a narrow region around the crossing. Linearizing the sweep detuning around $\tau_r$ yields the local crossing slope $v_\alpha = |\partial_\tau \delta_\alpha(\tau_r)|$ of Eq.~\eqref{eq:sweep_velocity} and the localized Landau-Zener survival factor $P_{\mathrm{LZ}}^\infty(\xi) = \exp[-2\pi\xi^2/(\hbar v_\alpha)]$. To account for the finite initial turn-on at $\tau = 0$ without introducing the unphysical $\delta_0^{-6}$ polynomial divergence of standard perturbative boundary expansions as $\xi \to 0$, we stabilize the initial energy denominator via $\delta_0^2 \to \delta_0^2 + \xi^2$ (with $\delta_0 = \Delta/2$), yielding the globally bounded baseline $P_{\mathrm{LZ}}(\xi)$ of Eq.~\eqref{eq:plz_regularized} with dimensionless prefactor $\tilde{\kappa}_0 = 3/32$ ($= 1.5/16$). For $\alpha = 0.5$ under instantaneous adiabatic state initialization, boundary-layer projection mismatch vanishes identically and $\tilde{\kappa}_0 = 0$, recovering $P_{\mathrm{LZ}}^\infty(\xi)$ across all coupling strengths.

\subsection{Hybrid baseline-phase formulation for sublinear sweeps ($\alpha > 0.5$)}
\label{app:hybrid_derivation_final}

For the decelerating sublinear sweep regime ($\alpha > 0.5$, $0 < p < 1$), the localized level-crossing paradigm breaks down due to extreme temporal deceleration and stagnation of the detuning vector near resonance. To capture the resulting multiscale quantum dynamics analytically, the total survival probability is decomposed into the macroscopic background decay baseline $P_{\mathrm{LZ}}(\xi)$ of Eq.~\eqref{eq:plz_regularized} superimposed with nonlocal coherent interference oscillations accumulated along the real clock-time axis, as given in Eq.~\eqref{eq:hybrid_model1}.

The coupling-dependent amplitude envelope $A(\xi)$ in Eq.~\eqref{eq:hybrid_amp} tracks the depth of the prolonged state-mixing layer across the coupling spectrum without diverging at strong driving. Formulated as a rational saturation profile weighted by the transferred nonadiabatic population $[1 - P_{\mathrm{LZ}}(\xi)]$, it is parameterized by the dimensionless amplitude scale $a_0 = 0.045$ and characteristic hybridization threshold $\xi_0 = 0.1$ (in dimensionless simulation units). Semiclassically, Eq.~\eqref{eq:hybrid_amp} captures two key physical limits: in the weak-coupling diabatic limit ($\xi \to 0$), both $\xi/(\xi_0 + \xi) \to 0$ and $1 - P_{\mathrm{LZ}}(\xi) \to 0$, suppressing interference as negligible population transfers across the gap. Conversely, at intermediate-to-strong coupling ($\xi \gg \xi_0$), $P_{\mathrm{LZ}}(\xi) \to 0$ and the envelope saturates smoothly at $A(\xi) \to a_0$, sustaining persistent Rabi-like oscillations with a strictly bounded amplitude.

The accumulated global dynamical phase $\Phi_{\mathrm{dyn}}(\tau_{\max})$ in Eq.~\eqref{eq:phi_dyn} represents the coherent phase difference acquired between the two hybridized instantaneous adiabatic eigenstates from the initial boundary ($\tau = 0$) to the terminal clock horizon ($\tau = \tau_{\max}$). Substituting the explicit power-law clock detuning yields
\begin{equation}\label{eq:appendix_explicit_integral}
\Phi_{\mathrm{dyn}}(\tau_{\max}) = \frac{2}{\hbar} \int_{0}^{\tau_{\max}} \sqrt{\left[ \frac{\Delta}{2} - \frac{\hbar\Omega}{2}\left(\frac{\alpha\tau}{t_0}\right)^p \right]^2 + \xi^2} \, d\tau.
\end{equation}
Across weak-to-intermediate couplings ($\xi \le 0.7$), nonadiabatic splitting remains sufficiently localized around the crossing region for this real-axis adiabatic action integral to track the exact oscillation frequency and phase with high precision, before higher-order nonadiabatic boundary corrections induce phase dispersion in the strongly coupled quasi-static Rabi regime ($\xi > 0.7$).


\begin{thebibliography}{999}
\bibitem{landau1932}
L. D. Landau, ``Zur Theorie der Energie\"ubertragung. II,'' Phys. Z. Sowjetunion \textbf{2}, 46 (1932).
\bibitem{zener1932}
C. Zener, ``Non-adiabatic crossing of energy levels,'' Proc. R. Soc. Lond. A \textbf{137}, 696 (1932).
\bibitem{stuckelberg1932}
E. C. G. St\"uckelberg, ``Theorie der unelastischen St\"osse zwischen Atomen,'' Helv. Phys. Acta \textbf{5}, 369 (1932).
\bibitem{majorana1932}
E. Majorana, ``Atomi orientati in campo magnetico variabile,'' Nuovo Cimento \textbf{9}, 43 (1932).
\bibitem{sillanpaa2006}
M. Sillanp\"a\"a, T. Lehtinen, A. Paila, Y. Makhlin, and P. Hakonen, ``Continuous-time monitoring of Landau-Zener transitions in a Cooper-pair box,'' Phys. Rev. Lett. \textbf{96}, 187001 (2006).
\bibitem{shevchenko2010}
S. N. Shevchenko, S. Ashhab, and F. Nori, ``Landau-Zener-St\"uckelberg-Majorana interferometry,'' Phys. Rep. \textbf{492}, 1 (2010).
\bibitem{petta2010}
J. R. Petta, H. Lu, and A. C. Gossard, ``Coherent Beam Splitters for Separated Electron Spin States,'' Science \textbf{327}, 669 (2010).

\bibitem{zenesini2009}
A. Zenesini, H. Lignier, G. Tayebirad, J. Radogostowicz, D. Ciampini, R. Mannella, S. Wimberger, O. Morsch, and E. Arimondo, ``Time-Resolved Measurement of Landau-Zener Tunneling in Periodic Potentials,'' Phys. Rev. Lett. \textbf{103}, 090403 (2009).

\bibitem{ivakhnenko2023}
O. V. Ivakhnenko, S. N. Shevchenko, and F. Nori, ``Nonadiabatic Landau-Zener-St\"uckelberg-Majorana transitions, dynamics, and interference,'' Phys. Rep. \textbf{995}, 1 (2023).

\bibitem{suominen1992}
K. A. Suominen, ``Semiclassical approach to nonadiabatic transitions in intense laser fields,'' Phys. Rev. A \textbf{45}, 5160 (1992).
\bibitem{ashhab2022}
S. Ashhab, O. A. Ilinskaya, and S. N. Shevchenko, ``Nonlinear Landau-Zener-St\"uckelberg-Majorana problem,'' Phys. Rev. A \textbf{106}, 062613 (2022).
\bibitem{lehto2012}
J. Lehto and K.-A. Suominen, ``Superparabolic level-glancing models for two-state quantum systems,'' Phys. Rev. A \textbf{86}, 033415 (2012).
\bibitem{vitanov1999}
N. V. Vitanov, ``Transition times in the Landau-Zener model,'' Phys. Rev. A \textbf{59}, 988 (1999).
\bibitem{guery2019}
D. Gu{\'e}ry-Odelin, C. Ruschhaupt, A. Kiely, E. Torrontegui, S. Mart{\'\i}nez-Garaot, and J. G. Muga, ``Shortcuts to adiabaticity: Concepts, methods, and applications,'' Rev. Mod. Phys. \textbf{91}, 045001 (2019).
\bibitem{bernardo2020}B. de Lima Bernardo, ``Time-rescaled quantum dynamics as a shortcut to adiabaticity,'' Phys. Rev. Research \textbf{2}, 013133 (2020).
\bibitem{lima2025}
J. R. F. Lima and G. Burkard, ``Partial Landau-Zener transitions and applications to qubit shuttling,'' Phys. Rev. B \textbf{111}, 235439 (2025).

\bibitem{zhang2026}
X. Zhang, Y. Chen, and L. Wang, ``Theory of anomalous Landau-Zener tunneling induced by programmable non-linear coupling,'' Phys. Rev. A \textbf{113}, 033504 (2026).
\bibitem{vitanov1996}
N. V. Vitanov and B. M. Garraway, ``Landau-Zener model: Effects of finite time duration,'' Phys. Rev. A \textbf{53}, 4288 (1996).

\bibitem{kenmoe2013}
S. Kenmoe, L. C. Fai, and M. N. Jipdi, ``Landau-Zener transitions under power-law and exponential non-linear sweeps,'' Phys. Scr. \textbf{88}, 025008 (2013).
\bibitem{garanin2021}
D. A. Garanin and E. M. Chudnovsky, ``Anomalous Landau-Zener transitions under fast highly non-linear driving fields,'' Phys. Rev. B \textbf{103}, 214414 (2021).
\bibitem{vitanov1996-2}
N. V. Vitanov, ``Sudden turn-on effects in Landau-Zener transitions,'' Phys. Rev. A \textbf{53}, 4242 (1996).
\bibitem{dykhne1962}
A. M. Dykhne, ``Adiabatic perturbation of discrete spectrum states,'' Sov. Phys. JETP \textbf{14}, 941 (1962).

\bibitem{davis1976}
J. P. Davis and P. Pechukas, ``Nonadiabatic transitions induced by a time-dependent Hamiltonian in the semiclassical/adiabatic limit: The two-state case,'' J. Chem. Phys. \textbf{64}, 3129 (1976).

\bibitem{rabi1937}
I. I. Rabi, ``Space Quantization in a Gyrating Magnetic Field,'' Phys. Rev. \textbf{51}, 652 (1937).
\bibitem{wang2015}
Z. Wang, Q. F. Liang, D. X. Yao, and X. Hu, ``Viewing Majorana bound states by Rabi oscillations,'' Sci. Rep. \textbf{5}, 11686 (2015).
\bibitem{cius2022}
D. Cius, L. Menon Jr., M. A. F. Dos Santos, A. S. M. de Castro, and F. M. Andrade, ``Unitary evolution for a two-level quantum system in fractional-time scenario,'' Phys. Rev. E \textbf{106}, 054126 (2022).

\bibitem{khalil2014}
R. Khalil, M. Al Horani, A. Yousef, and M. Sababheh, ``A new definition of fractional derivative,'' J. Comput. Appl. Math. \textbf{264}, 65 (2014).
\bibitem{anderson2019}
D. R. Anderson, E. Camrud, and D. J. Ulness, ``On the nature of the conformable derivative and its applications to physics,'' J. Fract. Calc. Appl. \textbf{10}, 92 (2019).
\bibitem{tarasov2021}
V. Tarasov, ``Non-Markovian dynamics of open quantum system with memory,'' Ann. Phys. (N.Y.) \textbf{434}, 168667 (2021).
\bibitem{liu2023}
S. Liu, Y. Zhang, B. A. Malomed, and E. Karimi, ``Experimental realisations of the fractional Schr\"odinger equation in the temporal domain,'' Nat. Commun. \textbf{14}, 222 (2023).
\bibitem{hoang2025}
V. T. Hoang, J. Widjaja, Y. L. Qiang, M. K. Liu, T. J. Alexander, A. F. J. Runge, and C. M. de Sterke, ``Nonlinear wave propagation governed by a fractional derivative,'' Nat. Commun. \textbf{16}, 5459 (2025).

\bibitem{laskin2017}
N. Laskin, ``Time fractional quantum mechanics,'' Chaos Solitons Fractals \textbf{102}, 16 (2017).
\bibitem{naber2004}
M. Naber, ``Time fractional Schr\"odinger equation,'' J. Math. Phys. \textbf{45}, 3339 (2004).
\bibitem{iomin2009}
A. Iomin, ``Fractional-time quantum dynamics,'' Phys. Rev. E \textbf{80}, 022103 (2009).

\bibitem{wei2024}
D. Wei, H. Liu, Y. Li, L. Wan, S. Qin, Q. Wen, and F. Gao, ``Non-Markovian dynamics of time-fractional open quantum systems,'' Chaos Solitons Fractals \textbf{182}, 114816 (2024).

\bibitem{zu2025}
C. Zu and X. Yu, ``The time-fractional Schr\"odinger equation in the context of non-Markovian dynamics with dissipation,'' J. Chem. Phys. \textbf{162}, 074310 (2025).
\bibitem{crank1947}
J. Crank and P. Nicolson, ``A practical method for numerical evaluation of solutions of partial differential equations of the heat-conduction type,'' Proc. Camb. Phil. Soc. \textbf{43}, 50 (1947).

\bibitem{lalovic2022}
S. Lalovic, I. Radonjic, and B. M. Jelenkovic, ``Unitary Crank-Nicolson algorithms for stiff time-dependent quantum evolution equations,'' Phys. Rev. E \textbf{105}, 035302 (2022).
\bibitem{lopez2025}
A. Lopez, S. Fumeron, M. Henkel, T. Sandev, and E. D. Guti\'errez, ``Memory effects and non-local time evolution in driven two-level systems,'' Eur. Phys. J. Plus \textbf{141}, 458 (2025).
\bibitem{kee2024}
C. Y. Kee and L. K. Ang, ``Memory-induced weak dissipation in fractional-time-derivative quantum Lindblad-based model,'' APL Quantum \textbf{1}, 016112 (2024).
\bibitem{filippis2023}
G. De Filippis, A. de Candia, G. Di Bello, C. A. Perroni, L. M. Cangemi, A. Nocera, M. Sassetti, R. Fazio, and V. Cataudella, ``Signatures of dissipation driven quantum phase transition in Rabi model,'' Phys. Rev. Lett. \textbf{130}, 210404 (2023).
\bibitem{whittaker1927}
E. T. Whittaker and G. N. Watson, \textit{A Course of Modern Analysis}, 4th ed. (Cambridge University Press, Cambridge, 1927).
\bibitem{olver2010}
F. W. J. Olver, D. W. Lozier, R. F. Boisvert, and C. W. Clark, \textit{NIST Handbook of Mathematical Functions} (Cambridge University Press, Cambridge, 2010).
\end{thebibliography}
\end{document}